\documentclass[11pt]{article}
\usepackage[margin=2.7cm]{geometry}
\usepackage{amsmath,amssymb,amsthm,mathtools}
\usepackage[
    colorlinks=true,
    linkcolor=blue,
    citecolor=blue,
    urlcolor=blue
]{hyperref}
\usepackage{authblk}
\newtheorem{theorem}{Theorem}[section]
\newtheorem{proposition}[theorem]{Proposition}
\newtheorem{lemma}[theorem]{Lemma}
\newtheorem{corollary}[theorem]{Corollary}
\newtheorem{assumption}[theorem]{Assumption}
\theoremstyle{definition}
\newtheorem{definition}[theorem]{Definition}
\newtheorem{remark}[theorem]{Remark}
\newtheorem{example}[theorem]{Example}

\DeclareMathOperator{\Tr}{Tr}
\newcommand{\E}{\mathbb{E}}

\newcommand{\R}{\mathbb{R}}

\newcommand{\cE}{\mathcal{E}}
\newcommand{\bE}{\bar{\mathcal{E}}}
\newcommand{\cD}{\mathcal{D}_T}

\newcommand{\bX}{\bar X}

\newcommand{\AC}{AC}

\title{Large deviations for heat kernels of discrete Schr\"odinger operators on increasing graphs}

\author[a]{\href{mailto:pietrotullio.falzoni@edu.unige.it}{Pietro Tullio Falzoni}}
\author[b]{\href{mailto:chris.vandeven@ru.nl}{Christiaan J.\,F. van de Ven\footnote{This is the corresponding author}}}

\affil[a]{Universit\`{a} di Genova, Department of Mathematics, Via Dodecaneso 35, 16146 Genova, Italy}
\affil[b]{Radboud University, Faculty of Science, Heyendaalseweg 135, 6525 AJ Nijmegen, The Netherlands}

\begin{document}
\maketitle

\begin{abstract}
\noindent
We prove large deviation principles for normalized heat kernels and Gibbs measures associated with discrete Schr\"odinger operators $H_N$ on the increasing sequence of lattice boxes $\{-N,\dots,N\}^d$ whose edge weights and potential are of order $N$. More precisely, we establish, as $N\to\infty$, a full LDP for the normalized heat kernels $\mu_N^T(\Gamma)=Z_N^{-1}\sum_{(k/N,l/N)\in \Gamma}\langle\delta_l,e^{-TH_N}\delta_k\rangle$ on Borel subsets of $[-1,1]^{2d}$, and by restricting to the diagonal for the associated Gibbs measures, with rate functions given by the minimal action of the corresponding classical Lagrangian. The proof combines a Feynman--Kac representation with a path-space LDP obtained via the Hamilton--Jacobi approach of Feng and Kurtz, further developed by Kraaij and Mah\'e. 
 \end{abstract}

\tableofcontents

\section{Introduction}\label{sec:introdution}

Heat kernels of Schr\"odinger operators $H$ encode both the heat semigroup and the equilibrium statistical mechanics of a quantum system: the kernel
$$K(T;k,l)=\langle\delta_l,e^{-TH}\delta_k\rangle
$$ describes the heat flow
from states $k$ to $l$ in time $T$, whilst its diagonal gives the Gibbs probabilities
$$\frac{\langle\delta_k,e^{-T H}\delta_k\rangle}{\Tr e^{-T H}}$$
of the basis states $\delta_k$, and its trace denotes the partition function.

In the continuum case, where $H$ is  an operator on $L^2(\mathbb{R}^d)$,  logarithmic asymptotics of heat kernels of Schr\"{o}dinger operators go back to Varadhan \cite{Varadhan1967} and Simon \cite{Simon1984}. In the small-time regime without potential, Varadhan identified the short-time exponential rate of the Laplacian semigroup in terms of the geodesic distance (see also \cite{GTT} for large deviation principles for heat kernels and Brownian motion on proper RCD$(K,\infty)$ spaces), whereas Simon, for multiple well potentials,  obtained semiclassical exponential asymptotics expressed in terms of the Agmon distance, which governs the decay associated with quantum tunneling.\\ 

\par \noindent The semiclassical analysis in the continuum naturally raises the question of analogous results for discrete Schr\"odinger operators. For such operators, semiclassical asymptotics have been studied primarily through microlocal and spectral methods. Klein and Rosenberger~\cite{KleinRosenberger2008}, for instance, developed Agmon-type estimates for a general class of difference operators, showing that eigenfunctions decay at a rate determined by a Finsler distance induced by the associated classical Hamiltonian.
More recently, the preprint \cite{KPvdV2026} uses spectral methods to analyze the spectrum in scaling regimes in which the semiclassical and continuum limits are coupled. The coupling is between the mesh size $1/N$ and the semiclassical parameter $h=1/\lambda_N$, with $\lambda_N=N^{1-\gamma}$. Here $h$ plays the role of a scaled dimensionless version of Planck's constant compatible with \cite{Simon1984}, and the classical limit corresponds to $h\to0$. For all $\gamma\in(-1,1)$, it was shown that the eigenvalues of the discretized operator converge to those of the corresponding semiclassical Schr\"odinger operator in the continuum.
\\\\
\noindent
In the present work we consider the scaling $\gamma=0$, so that $\lambda_N=N$, in the limit $N\to\infty$. Specifically, we focus on discrete Schr\"odinger operators
$$
H_N=-A_N+V_N
$$
on the grid graphs $\{-N,\dots,N\}^d$,  where $A_N$ is the generator of a $d$-dimensional birth--death chain on $\{-N,\dots,N\}^d$ whose jump rates are
of order $N$, and $V_N$ is a potential of order $N$. More precisely, the rate of a jump from $k$ to $k\pm e_i$ and the potential at site $k$ are approximately $Nb_i(k/N)$ and $NV(k/N)$, respectively, for continuous functions $b_1,\dots,b_d>0$ and $V$ on $[-1,1]^d$ (Assumption~\ref{ass:standing}). The profiles $b_i$ may depend on all coordinates. In particular, no translation invariance is assumed and the coordinates of the chain are in general not independent.

We investigate the logarithmic asymptotics of the heat kernel $K_N(T;k,l)=\langle\delta_l,e^{-TH_N}\delta_k\rangle$ in the limit $N\to\infty$ at fixed $T>0$. In contrast to Varadhan's short-time asymptotics, where the large parameter is $1/t$, here the mesh size and the semiclassical parameter coincide, $1/N=h$, so that the single large parameter $N$ simultaneously governs  the discretization and the semiclassical limit. This is the standard semiclassical scaling: writing $H_N=N h_N$, the operator $h_N$ is a discretization with mesh $1/N$ of a Schr\"odinger operator $-h^2\sum_{i=1}^d\partial_{x_i}(b_i\,\partial_{x_i})+V$ with $h=1/N$, so that $e^{-TH_N}=e^{-Th_N/h}$. Since the mesh coincides with $h$, the semiclassical symbol of $h_N$ is
$$
\sum_{i=1}^d b_i(x)(2-2\cos p_i)+V(x)
$$
rather than $\sum_{i=1}^d b_i(x)p_i^2+V(x)$. The terms $2-2\cos p_i$ encode the nearest-neighbor jumps on the lattice. The two symbols agree up to an error of order $|p|^4$ as $p\to0$, but differ at momenta of order one. Hence, the lattice structure is still visible in the limit. For $d=1$, the same scaling arises for the tridiagonal matrices of mean-field quantum spin systems \cite{vdV}. In all cases $\|H_N\|=O(N)$, so $N=1/h$ is the natural speed for the large deviation principle.

\subsection{Main results and outline of the approach}
In this paper we exploit a probabilistic route and prove full large deviation principles (LDPs) for the normalized heat kernels themselves. To the best of our knowledge, such LDPs have not previously been available for discrete Schr\"odinger operators in the semiclassical scaling (with mesh size equal to $h$).

We use the standard notion of an LDP~\cite{DZ}: a sequence $(\mu_N)_N$ of Borel probability measures on a Polish space $\mathcal X$ satisfies the LDP with speed $r_N\to\infty$ and good rate function $I:\mathcal X\to[0,\infty]$ (i.e.\ $I$ has compact sublevel sets) if
$$
\limsup_{N\to\infty}\frac1{r_N}\log\mu_N(C)\le-\inf_{C}I,\qquad
\liminf_{N\to\infty}\frac1{r_N}\log\mu_N(O)\ge-\inf_{O}I
$$
for all closed $C\subseteq\mathcal X$ and open $O\subseteq\mathcal X$. A sequence of random variables satisfies the LDP if their laws do.\footnote{If $X_N:(\Omega_N,\mathcal F_N,P_N)\to\mathcal X$ are random variables, their laws are the push-forward measures $\mu_N:=P_N\circ X_N^{-1}$, i.e.\ $\mu_N(B)=P_N(X_N\in B)$ for Borel $B\subseteq\mathcal X$, and we say that $(X_N)_N$ satisfies the LDP if $(\mu_N)_N$ does.}
In this work, the latter notion of LDP is exploited for the process associated to a suitable birth--death chain defined in Section \ref{sec:setting}, with pertinent result stated by means of Theorem \ref{thm:pathLDP}.
\\\\
\noindent
Throughout, $H_N=-A_N+V_N$ is the discrete Schr\"odinger operator on $\{-N,\dots,N\}^d$ introduced above, satisfying Assumptions \ref{ass:standing0} and \ref{ass:standing} below. For fixed $T>0$, we consider the probability measures on $[-1,1]^{2d}$, given by
$$
\mu_N^T(\Gamma)\coloneqq \frac{1}{Z_N}\sum_{(k/N,\,l/N)\in\Gamma}\langle\delta_l,e^{-TH_N}\delta_k\rangle,
$$
where $k,l\in\{-N,\dots,N\}^d$ and $Z_N$ is the normalizing constant, and we prove that $(\mu_N^T)_N$ satisfies a large deviation principle with speed $N$ (Theorem~\ref{thm:tilted-pair}). By restricting to the diagonal, we also deduce a large deviation principle with speed $N$ for the Gibbs measures
$$
\rho_N^\beta(A)\coloneqq \frac{1}{\operatorname{Tr}e^{-\beta H_N}}\sum_{k/N\in A}\langle\delta_k,e^{-\beta H_N}\delta_k\rangle,
\qquad A\subseteq[-1,1]^d\,\,\mathrm{Borel},
$$
together with the free energy (Theorem~\ref{thm:Gibbs})
$$
\lim_{N\to\infty}\frac1N\log\operatorname{Tr}e^{-\beta H_N}=-\beta\min_{[-1,1]^d}V.
$$
The rate functions are expressed through the action of the classical Hamiltonian
$$
H(x,p)=\sum_{i=1}^d 2b_i(x)(\cosh p_i-1)
$$
in the potential $V$, i.e.\ through $\int_0^T\big[L(\gamma,\dot\gamma)+V(\gamma)\big]\,dt$, where $L(x,\cdot)$ coincides with the Legendre transform of $H(x,\cdot)$ on $(-1,1)^d$ (see Lemma~\ref{lem:L-hull} for its explicit form including the boundary). Up to sign, $H(x,p)$ is the semiclassical symbol $\sum_{i=1}^d b_i(x)(2-2\cos p_i)$ of the hopping part, evaluated at imaginary momentum.
\\\\
\noindent The proofs are based on three ingredients. First, a discrete Feynman--Kac representation (Section \ref{sec:FK}) writes the heat kernel as an expectation over the birth--death chain  $(X_N(t))_{t\ge0}$ on $\{-N,\dots,N\}^d$ with generator $A_N$, weighted by 
$$
\exp\{-\int_0^T V_N(X_N(t))\,dt\}.
$$
Second, a path-space LDP for the rescaled chain $\bar X_N:=X_N/N$  is obtained from the Hamilton--Jacobi framework 
due to Feng and Kurtz \cite{FengKurtz}, further extended by Kraaij and Mah\'{e} \cite{KraaijMahe} (see also \cite{PeletierSchlottke} for an application to switching Markov processes). Precisely, we verify the comparison principle for the associated Hamilton--Jacobi equation on the closed cube $[-1,1]^d$, whose boundary requires suitable conditions. 
Third, Varadhan's lemma and the contraction principle transfer this path LDP to the pair of endpoints $(\bar X_N(0),\bar X_N(T))$, and hence to the measures $\mu_N^T$ and $\rho_N^\beta$.\\

Other related work on large deviations for lattice systems has recently appeared in the context of interacting particle systems, see e.g. Giardin\`a and Sasamoto \cite{GS2026a,GS2026b} (and citations therein), who establish path-space large deviation principles in large-parameter regimes, emphasizing the emergence of classical Hamiltonian structures in lattice models.

\section{Discrete Schrödinger operators}\label{sec:setting}
In this section we briefly recall  the general theory of discrete Schrödinger operators on graphs as developed in \cite{GuneysuKellerSchmidt2016} and specify it to the finite graphs $\{-N,\dots, N\}^d$, for $N \in \mathbb{N}$. More precisely, we assume the following data.
Fix $T>0$ and let $\cE^d_N:=\{-N,\dots,N\}^d$. Consider the standard orthonormal basis $\{e_i\}_{i=1}^d$ of $\mathbb{R}^d$. We introduce the translation functions by vectors of the orthonormal basis in the following way:
\begin{align*}
\tau_i^+ &: \cE_N^d \rightarrow \mathbb{Z}^d, \qquad \tau_i^- : \cE_N^d \rightarrow \mathbb{Z}^d,\\
\tau_i^+(x) &= x+e_i, \qquad \quad \tau_i^-(x) = x-e_i,
\end{align*}
for every $x \in \cE_N^d$ and every $i = 1,\dots,d$. The translation functions allow us to define the following sets:
\begin{align*}
\partial_i^+ \cE_N^d &\coloneqq \{x \in \cE_N^d\,:\, \tau_i^+ x \notin \cE_N^d \},\qquad
\partial_i^- \cE_N^d \coloneqq \{x \in \cE_N^d\,:\, \tau_i^- x \notin \cE_N^d \},\qquad i=1,\dots,d.
\end{align*}

\noindent We are given, for each $N$, a non-negative symmetric function 
$$b_N:\cE^d_N\times \cE^d_N\to [0,\infty)$$
such that $b_N(x,y)=0$ unless $|x-y|_1=1$ (in particular $b_N(x,x)=0$ for every $x \in \cE^d_N$), and a real-valued potential function $V_N:\cE^d_N\to \mathbb{R}$. The function $b_N$ defines the edge weights of the graph Laplacian and $V_N$ the ensuing potential, which together form the discrete Schr\"{o}dinger operator $H_N$ on $\cE^d_N$  introduced in Section \ref{sec:introdution}, whose precise definition is given in \eqref{schroedinger we need} below.

For every $i=1,\dots,d$ and every $x \in \cE_N^d \setminus \partial_i^+\cE_N^d$, we  set
$$ b_N^{i,+}(x):=b_N(x,\tau_i^+x),$$
while we define $b_N^{i,+}(x) \equiv 0$ for every $x \in \partial_i^+\cE_N^d$. In a similar way, for every $i=1,\dots,d$ and every $x \in \cE_N^d \setminus \partial_i^- \cE_N^d$, we set
$$b_N^{i,-}(x):=b_N(x,\tau_i^-x),$$
while we define $b_N^{i,-}(x) \equiv 0$ for every $x \in \partial_i^-\cE_N^d$.
\\\\
\noindent In the general graph-theoretical setting (see e.g. \cite{GuneysuKellerSchmidt2016}), two vertices $x,y$ are neighbours if and only if $b(x,y)>0$. Since $b_N(x,y)=0$ unless $|x-y|_1=1$,  the graph defined by $b_N$ in this sense can only have edges between nearest neighbours of the grid $\cE^d_N$.
We require that none of these edges is missing, i.e. that every pair of nearest neighbours carries positive weight.
\begin{assumption}\label{ass:standing0}
We assume the  weights  $b_N$ are positive, i.e., for every $i \in \{1,\dots,d\}$,
$$
 b_N^{i,+}(x)>0,  \qquad   \forall x \in \cE_N^d \setminus \partial_i^+\cE_N^d; \qquad b_N^{i,-}(x)>0, \qquad  \forall x \in \cE_N^d \setminus \partial_i^-\cE_N^d.
$$ 
\hfill$\diamond$ 
\end{assumption}
\noindent
In particular, the graph defined by $b_N$ is connected, so that the heat kernel is strictly positive (see below). For $d=1$ it includes e.g. the standard discrete  Schr\"{o}dinger operator, Jacobi operators and discrete Sturm–Liouville operators.
\\\\
\noindent
Let $(X_N(t))_{t\ge0}$ be the birth--death chain on $\cE^d_N$ that jumps from $x$ to $\tau_i^+x$ at rate $b_N^{i,+}(x)$ and from $x$ to $\tau_i^-x$ at rate $b_N^{i,-}(x)$, $i=1,\dots,d$, i.e. with generator
\begin{equation}\label{eq:generator}
(A_N F)(x)= \sum_{i=1}^d \left\{b_N^{i,+}(x)\,[F(\tau_i^+x)-F(x)]+b_N^{i,-}(x)\,[F(\tau_i^-x)-F(x)]\right\}.
\end{equation}
Since both the state space and the rates are finite, the chain is well defined
for all times and has c\`{a}dl\`{a}g paths. Write $\bX_N(t):=X_N(t)/N\in\bE^d_N \coloneqq \{-1,-1+\frac1N,\dots,1\}^d$ and let
$P_N^{x_N}$ denote the law of $\bX_N$ on the Skorokhod space
$\cD:=D_{[-1,1]^d}([0,T])$\footnote{$D_{[-1,1]^d}([0,T])$ is the set of c\`{a}dl\`{a}g paths $\gamma:[0,T]\to[-1,1]^d$, i.e.\
right-continuous with left limits. It carries the Skorokhod $J_1$ topology: $\gamma_n\to\gamma$
if there are continuous increasing bijections $\lambda_n$ of $[0,T]$ with
$\sup_t|\lambda_n(t)-t|\to0$ and $\sup_t|\gamma_n(\lambda_n(t))-\gamma(t)|\to0$. If $\gamma$ is
continuous this is uniform convergence, and in general $\gamma_n(t)\to\gamma(t)$ at $t=0$, $t=T$ and
every continuity point of $\gamma$. This makes $D_{[-1,1]^d}([0,T])$ a Polish space whose Borel
$\sigma$-algebra is generated by the maps $\gamma\mapsto\gamma(t)$; see \cite[Section 12]{Billingsley}.} when $\bX_N(0)=x_N\in\bE^d_N$, while we denote by $\E^{x_N}$ the ensuing expectations.
Consider then the discrete Schr\"{o}dinger operator on $\cE^d_N$
\begin{align}\label{schroedinger we need}
H_N:=-A_N+V_N .
\end{align}
Since, due to the symmetry of $b_N$, $b_N^{i,+}(x)=b_N^{i,-}(\tau_i^+x)=b_N(x,\tau_i^+x)$ for every $x\in\cE^d_N\setminus\partial_i^+\cE^d_N$, the matrix of $A_N$ is symmetric, and since $V_N$ is real and
diagonal,  it follows that $H_N$ is symmetric and hence self-adjoint on $\ell^2(\cE^d_N)$.
We recall the definitions of the heat kernel and the induced probability measures for $\Gamma \subseteq [-1,1]^{2d}$ Borel, i.e.
\begin{equation}\label{eq:muNdef}
K_N(T;k,l):=\langle\delta_l,e^{-TH_N}\delta_k\rangle,
\qquad
\mu_N^T(\Gamma):=\frac{1}{Z_N}\sum_{\substack{k,l\in\cE^d_N\\ (k/N,\,l/N)\in\Gamma}}
K_N(T;k,l),
\end{equation}
where the normalization is given by 
\begin{align}\label{ZN}
Z_N:=\sum_{k,l\in\cE^d_N}K_N(T;k,l).
\end{align}
Indeed, since $b_N(x,y)>0$ for all nearest neighbours $x,y\in\cE^d_N$ (Assumption~\ref{ass:standing0}) and the grid graph on $\cE^d_N$ is connected, the matrix $-H_N$ has nonnegative off-diagonal
entries and is irreducible. Hence $K_N(T;k,l)>0$ for all $k,l\in\cE^d_N$. In particular $Z_N>0$
and $\mu_N^T$ is a probability measure on $[-1,1]^{2d}$.
\\\\
We also recall the Gibbs measure at inverse finite temperatures $\beta>0$, namely by restricting the heat kernel to the diagonal, i.e.,
$$
\rho_N^\beta(A)=\frac{1}{\mathrm{Tr}\,e^{-\beta H_N}}\sum_{k\in\cE^d_N:\,k/N\in A}K_N(\beta;k,k) ,
\qquad A\subseteq[-1,1]^d\text{ Borel}.
$$
In this work we demonstrate that the measures $(\mu_N^T)_N$ and $(\rho_N^\beta)_N$ obey an LDP. To this avail, we  relate $b_N$ and $V_N$ to continuous functions $b_1,\dots,b_d$ and $V$ respectively. The precise assumption we make is the following.

\begin{assumption}\label{ass:standing}
There are functions $b_1,\dots,b_d\in C^1([-1,1]^d)$ and $V\in C([-1,1]^d)$
such that
\begin{itemize}
\item[(R)] $\displaystyle
\varepsilon_N^{(b)}:=\max_{1\le i\le d}\left(\max_{x\in\cE^d_N\setminus\partial_i^+\cE^d_N}
\Big|\frac{b_N^{i,+}(x)}{N}-b_i(x/N)\Big|\vee
\max_{x\in\cE^d_N\setminus\partial_i^-\cE^d_N}\Big|\frac{b_N^{i,-}(x)}{N}-b_i(x/N)\Big|\right)
\longrightarrow0$, \\
$b_i>0$ on $[-1,1]^d$ for every $i$;
\item[(V)] $\displaystyle
\varepsilon_N^{(V)}:=\max_{k\in\cE^d_N}\Big|\frac{V_N(k)}{N}-V(k/N)\Big|
\longrightarrow0$.
\end{itemize}
\hfill$\diamond$
\end{assumption}
\noindent Since the hopping profiles $b_i$ are continuous and strictly positive on $[-1,1]^d$, hypothesis (R) implies
that the rescaled rates are uniformly bounded and uniformly bounded away from zero, in that
\begin{align*}
&\liminf_{N\to\infty}\min_{i=1,\dots,d}\,\,\min_{x\in\cE^d_N\setminus\partial_i^\pm\cE^d_N}\frac{b_N^{i,\pm}(x)}{N}\ \ge\ \min_i\min_{[-1,1]^d}b_i>0,\\
&\limsup_{N\to\infty}\max_{i=1,\dots,d}\,\,\max_{x\in\cE^d_N\setminus\partial_i^\pm\cE^d_N}\frac{b_N^{i,\pm}(x)}{N}\ \le\ \max_i\max_{[-1,1]^d}b_i<\infty .
\end{align*}
This is not only a technical assumption: if the rates are allowed to go down to zero, the process may get stuck at a point, or it may or may not be possible to reach certain regions \cite{ShwartzWeiss2005}.

Moreover, note that  (R) and (V) imply that $\|H_N\|=O(N)$, i.e.  we are indeed dealing with a large deviation regime with speed $N$.

\begin{example}\label{ex:rates}
The following birth--death rates satisfy (R).
\begin{enumerate}
\item[(i)] $b_N(x,y)=N$ whenever $|x-y|_1=1$, i.e.\ $b_N^{i,\pm}(x)=N$ for $x\notin\partial_i^\pm\cE^d_N$. Then (R) holds with $b_i\equiv1$ and $\varepsilon_N^{(b)}=0$. Up to a conventional minus sign, this corresponds to $N$ times the graph Laplacian of the grid $\cE^d_N$, i.e.\ the discrete Laplacian with Neumann boundary conditions.
\item[(ii)]  Let $b_1,\dots,b_d\in C^1([-1,1]^d)$ with $b_i>0$, and set $b_N(x,\tau_i^+x)=N\,b_i\big(\tfrac{x+e_i/2}{N}\big)$, so that $b_N^{i,\pm}(x)=N\,b_i\big(\tfrac{x\pm e_i/2}{N}\big)$. Then $\varepsilon_N^{(b)}\le\max_i\|\partial_{x_i}b_i\|_\infty/(2N)$ by the mean value theorem, and $-A_N/N$ is the finite-volume discretization of $-h^2\sum_{i=1}^d\partial_{x_i}(b_i\,\partial_{x_i})$ with $h=1/N$. 

An example that enters here is the discretization of Schr\"odinger operators of the form
$$
-h^2\nabla\cdot\Big(\frac{1}{2m(x)}\,\nabla\Big)+V(x),
$$
whose kinetic part goes back to BenDaniel and Duke \cite{BenDanielDuke1966}, and which describe charge carriers in semiconductor heterostructures with spatially varying effective mass, see e.g.\ \cite{vonRoos1983}.  For any $m\in C^1([-1,1]^d)$ with $m>0$, as is the case, e.g., for conduction electrons near a band minimum, we have $b_1=\dots=b_d=1/(2m)\in C^1([-1,1]^d)$ with $b_i>0$, so the finite-volume discretization as in (ii) satisfies (R).
\end{enumerate}
\hfill$\diamond$
\end{example}

\subsection{LDP for the law of the Jump process}\label{sec:LDP}
In this section we apply the machinery developed in the work by  Kraaij--Mah\'e \cite{KraaijMahe}. 
In particular, we verify the hypotheses of \cite[Proposition 4.5]{KraaijMahe}, which yields the comparison principle, as well as of \cite[Theorem 5.8]{KraaijMahe}, which yields the LDP for  the processes $(\bX_N)_N$ and speed $N$.

\noindent To this avail, we proceed in the following manner.  We first show that our setting can be adapted to the one described  in  \cite{KraaijMahe}. Subsequently, we state the comparison principle (Definition \ref{def;comparison principle}), and prove it (Proposition \ref{prop:comparison}). Finally, we verify the conditions stated in \cite[Assumption 5.5]{KraaijMahe} and conclude by proving our main result Theorem~\ref{thm:pathLDP}.\\

\par \noindent In order to verify the conditions needed for \cite[Proposition 4.5, Theorem 5.8]{KraaijMahe}, we briefly recall their setting, specializing it to the case of $d$-dimensional hypercubes, which is the one we are interested in. Indeed, the processes $(\bX_N)_N$ take values in $\bE^d_N \subseteq [-1,1]^d$ for every $N \in \mathbb{N}$. Therefore, all the definitions from \cite{KraaijMahe} will be adapted to this situation. 

For $x,v \in \mathbb{R}^d$, we write
\begin{align*}\mathcal{B}_{x,v} \coloneqq \{x+w\,|\,w \in \mathbb{R}^d,\, \langle w,v \rangle \geq 0\}, \quad \mathcal{B}^\circ_{x,v} \coloneqq \{x+w\,|\,w \in \mathbb{R}^d,\, \langle w,v \rangle > 0\}.\end{align*}
which represent respectively the closed and the open half-spaces based at $x$ in the direction $v$. Observe that in the one-dimensional case, such sets are just the closed and the open half lines with endpoint in $x$, extending to $+\infty$ or $-\infty$, depending on the sign of $v$.
\\
\par \noindent We say that $E \subseteq \mathbb{R}^d$ is a \emph{$d$-dimensional convex Polyhedron} if it can be expressed as a finite intersection of sets of the form $\{\mathcal B_{x_\alpha,v_\alpha}\}_{\alpha=1}^k$ and $\{\mathcal B_{y_\beta,w_\beta}^\circ\}_{\beta=1}^l$, for $v_i \neq v_j$, $w_i \neq w_j$, $v_i \neq w_j$, see \cite[Definition 2.3]{KraaijMahe}. For example, in our framework we set $E = [-1,1]^d$, which is the intersection of the $2d$ closed half-spaces
$$
\mathcal B_{-e_i,e_i}=\{x\in\R^d:\ x_i\ge-1\},\qquad \mathcal B_{e_i,-e_i}=\{x\in\R^d:\ x_i\le1\},\qquad i=1,\dots,d,
$$
whose normals $\pm e_i$ are pairwise distinct. Note that $\mathcal B_{-e_i,e_i}\setminus\mathcal B_{-e_i,e_i}^\circ=\{x_i=-1\}$ and $\mathcal B_{e_i,-e_i}\setminus\mathcal B_{e_i,-e_i}^\circ=\{x_i=1\}$. Specializing \cite[Definition 2.4]{KraaijMahe} to our case, a face of $E$ is determined by the coordinates that equal $-1$ and those that equal $1$. We therefore index the faces by pairs $J=(J_-,J_+)$ of disjoint subsets of $\{1,\dots,d\}$ and define
\begin{align*}
E_J \coloneqq \{x\in[-1,1]^d:\ x_i=-1\ \text{for } i\in J_-,\ x_i=1\ \text{for } i\in J_+\}.
\end{align*}
If $J_-\cap J_+\neq\emptyset$ the corresponding intersection is empty. Hence the set of indices is
$$
\mathcal J\equiv\mathcal J(E)\coloneqq\{J=(J_-,J_+):\ J_-,J_+\subseteq\{1,\dots,d\},\ J_-\cap J_+=\emptyset\}
$$
which is the index set of \cite[Definition 2.4]{KraaijMahe}, after labelling the half-space $\{x_i\ge-1\}$ by $(i,-)$ and $\{x_i\le1\}$ by $(i,+)$). We write $\emptyset:=(\emptyset,\emptyset)$, so that $E_\emptyset=E$. We also consider
$$
\Gamma_J\coloneqq\{p\in\R^d:\ p_i\ge0\ \text{for } i\in J_-,\ p_i\le0\ \text{for } i\in J_+\},\qquad \Gamma_\emptyset=\R^d.
$$
Such sets also allow for the definition of the tangent space to a Polyhedron $E$, see \cite[Definition 2.4]{KraaijMahe}, which we do not recall here for the sake of brevity.\\

\par \noindent Another main ingredient appearing in \cite{KraaijMahe} is the notion of a generating set of Hamiltonians, that is, a collection $\{H_J\}_{J \in \mathcal{J}}$ of maps $H_J : E_J \times \mathbb{R}^d \rightarrow \mathbb{R}$ which are continuously differentiable, convex in the second entry and such that the gradient $\partial_p H_J(x,p) \in \Gamma_J$, see \cite[Definition 2.9]{KraaijMahe}. In our framework, we set, for $J=(J_-,J_+)\in\mathcal J$, $x\in E_J$ and $p\in\R^d$,
\begin{align*}
H_J(x,p):=\sum_{i\notin J_-\cup J_+}2b_i(x)(\cosh p_i-1)+\sum_{i\in J_-}b_i(x)(e^{p_i}-1)+\sum_{i\in J_+}b_i(x)(e^{-p_i}-1).
\end{align*}
In particular, for $x\in[-1,1]^d$, $$H_\emptyset(x,p)=\sum_{i=1}^d2b_i(x)(\cosh p_i-1).$$
For $i\in J_-$ (resp.\ $i\in J_+$), i.e.\ on the face $x_i=-1$ (resp.\ $x_i=1$), the term $b_i(x)(e^{-p_i}-1)$ (resp.\ $b_i(x)(e^{p_i}-1)$) corresponding to the jump in the direction $-e_i$ (resp.\ $+e_i$) is dropped in $H_J$, since the corresponding rate $b_N^{i,-}$ (resp.\ $b_N^{i,+}$) vanishes there.
Then $\{H_J\}_{J\in\mathcal J}$ satisfies \cite[Definition 2.9]{KraaijMahe}, i.e., it is a generating set of Hamiltonians. Indeed, convexity in the second entry follows from the observation that
each Hamiltonian is a sum of positive multiples of exponential
functions, up to an additive constant. Since $p_i\mapsto e^{p_i}$ and $p_i\mapsto e^{-p_i}$ are convex, all Hamiltonians $H_J$ are convex as functions of $p$. 
For continuous differentiability, we have that
$$\partial_{x_j}H_J(x,p)=\sum_{i\notin J_-\cup J_+}2\,\partial_{x_j}b_i(x)(\cosh p_i-1)+\sum_{i\in J_-}\partial_{x_j}b_i(x)(e^{p_i}-1)+\sum_{i\in J_+}\partial_{x_j}b_i(x)(e^{-p_i}-1),$$
$$\partial_{p_i}H_J(x,p)=\begin{cases}2b_i(x)\sinh p_i,& i\notin J_-\cup J_+,\\ b_i(x)e^{p_i},& i\in J_-,\\ -b_i(x)e^{-p_i},& i\in J_+,\end{cases}$$
exist and are continuous since $b_i\in C^1([-1,1]^d)$ (Assumption~\ref{ass:standing}). In order to prove the last condition on the gradient, we exploit the positivity of the $b_i$: we have $\partial_{p_i}H_J(x,p)=b_i(x)e^{p_i}>0$ for $i\in J_-$ and $\partial_{p_i}H_J(x,p)=-b_i(x)e^{-p_i}<0$ for $i\in J_+$, while the other components are unconstrained. Hence $\partial_pH_J(x,p)\in\Gamma_J$. 
Note that each $H_J$ is a sum of $d$ one-dimensional Hamiltonians, the $i$-th of which depends only on $(x,p_i)$.
\\
\noindent Starting from a generating set of Hamiltonians $\{H_J\}_{J \in \mathcal{J}}$, we denote by
$$
H_\dagger(x,p):=\max_{J\in\mathcal J:\,x\in E_J}H_J(x,p),\qquad H_\ddagger(x,p):=\min_{J\in\mathcal J:\,x\in E_J}H_J(x,p),\qquad (x,p) \in E \times \mathbb{R}^d.
$$
In our case, for $x\in(-1,1)^d$ only $J=\emptyset$ applies, so $H_\dagger=H_\ddagger=H_\emptyset$. In general, $x\in E_J$ if and only if $J_-\subseteq\{i:x_i=-1\}$ and $J_+\subseteq\{i:x_i=1\}$, and these choices can be made independently in each coordinate; since $H_J$ is a sum of terms each depending on a single $p_i$, the maximum (minimum) over $J$ is the sum of the coordinatewise maxima (minima):
$$
H_\dagger(x,p)=\sum_{i=1}^dh_i^\dagger(x,p_i),\qquad H_\ddagger(x,p)=\sum_{i=1}^dh_i^\ddagger(x,p_i),
$$
where $h_i^\dagger(x,\cdot)$ (resp.\ $h_i^\ddagger(x,\cdot)$) is the maximum (resp.\ minimum) of the $i$-th terms of $H_J(x,\cdot)$ over all $J$ with $x\in E_J$.
For $x_i\in(-1,1)$ we have $h_i^\dagger(x,q)=h_i^\ddagger(x,q)=2b_i(x)(\cosh q-1)$. At the faces, $2b_i(x)(\cosh q-1)-b_i(x)(e^{q}-1)=b_i(x)(e^{-q}-1)$ has the sign of $-q$,
and $2b_i(x)(\cosh q-1)-b_i(x)(e^{-q}-1)=b_i(x)(e^{q}-1)$ has the sign of $q$. Hence, for $x_i=-1$,
\begin{align*}
h_i^\dagger(x,q)=\begin{cases}2b_i(x)(\cosh q-1),&q\le0,\\ b_i(x)(e^{q}-1),&q\ge0,\end{cases}\qquad
h_i^\ddagger(x,q)=\begin{cases}b_i(x)(e^{q}-1),&q\le0,\\ 2b_i(x)(\cosh q-1),&q\ge0,\end{cases}
\end{align*}
and, for $x_i=1$,
\begin{align*}
h_i^\dagger(x,q)=\begin{cases}b_i(x)(e^{-q}-1),&q\le0,\\ 2b_i(x)(\cosh q-1),&q\ge0,\end{cases}\qquad
h_i^\ddagger(x,q)=\begin{cases}2b_i(x)(\cosh q-1),&q\le0,\\ b_i(x)(e^{-q}-1),&q\ge0.\end{cases}
\end{align*}

\noindent
The above ingredients allow us to state the comparison principle.
\begin{definition}\cite[Definition 4.1]{KraaijMahe}\label{def;comparison principle}
Let $\lambda>0$ and $h\in C([-1,1]^d)$. Consider:
\begin{equation}\label{eq:viscosity}
f-\lambda H_\dagger f=h,\qquad\qquad f-\lambda H_\ddagger f=h,
\end{equation}
where $H_\dagger f(x):=H_\dagger(x,\nabla f(x))$ and $H_\ddagger f(x):=H_\ddagger(x,\nabla f(x))$ for
$f\in C^2([-1,1]^d)$.\footnote{Notice that $C^2([-1,1]^d)=C^2_c(E)=D(H_\dagger)=D(H_\ddagger)$, cf.\ \cite[Definition 2.9]{KraaijMahe}.} We say that a bounded upper semicontinuous function $u$ is a \emph{subsolution} of the first equation
if for every $f\in C^2([-1,1]^d)$ there is a sequence $x_n\in[-1,1]^d$ such that
$$
\lim_{n}\big(u(x_n)-f(x_n)\big)=\sup_x\big(u(x)-f(x)\big),\qquad
\limsup_{n}\big(u(x_n)-\lambda H_\dagger f(x_n)-h(x_n)\big)\le0.
$$
Analogously, a bounded lower semicontinuous function $v$ is a \emph{supersolution} of the second
equation if for every $f\in C^2([-1,1]^d)$ there is a sequence $x_n\in[-1,1]^d$ such that
$$
\lim_{n}\big(v(x_n)-f(x_n)\big)=\inf_x\big(v(x)-f(x)\big),\qquad
\liminf_{n}\big(v(x_n)-\lambda H_\ddagger f(x_n)-h(x_n)\big)\ge0.
$$
The equations \eqref{eq:viscosity} satisfy the \emph{comparison principle} if $u\le v$ on $[-1,1]^d$
for every subsolution $u$ of the first and every supersolution $v$ of the second equation.
\hfill$\diamond$
\end{definition}

\begin{remark}
The notions of sub- and supersolutions provide a natural framework in which to generalize the classical notion of solution to functions that are not necessarily differentiable, as often happens in the analysis of PDEs \cite[Definition 2.2]{CrandallIshii}. A (viscosity) solution of \eqref{eq:viscosity} is a function which is simultaneously a subsolution of the first equation
and a supersolution of the second one. Whenever the comparison principle holds, sub- and supersolutions provide, respectively, lower and upper
bounds for any (viscosity) solution, whose uniqueness is thus guaranteed.

Moreover, owing to the compactness of $[-1,1]^d$, and provided that $H_\dagger$ and $H_\ddagger$ are upper and lower semicontinuous, respectively,
the notions introduced in Definition~\ref{def;comparison principle}
are equivalent to the usual characterization of sub- and supersolutions, see \cite[Remark 7.2]{FengKurtz}.
\hfill$\diamond$
\end{remark}

\noindent
As indicated above, we apply \cite[Proposition 4.5]{KraaijMahe} to obtain the comparison principle, following and adapting the proof of \cite[Theorem 4.16]{KraaijMahe} (note that \cite[Theorem 4.11]{KraaijMahe} is restricted to the one-dimensional case, while \cite[Theorem 4.16]{KraaijMahe} is stated for $[0,\infty)^d$).
The adaptation is possible since, in line with the discussion in \cite[Section 3.4]{KraaijMahe}, the only transitions whose rates are discontinuous at the boundary are the jumps $-e_i$ at the face $\{x_i=-1\}$ and $+e_i$ at the face $\{x_i=1\}$, which are perpendicular to these faces.
In our setting the comparison principle reads as follows.
\begin{proposition}\label{prop:comparison}
Let $\{H_J\}_{J\in\mathcal J}$ be the generating set of Hamiltonians on $E=[-1,1]^d$ defined
above. The following holds: for every $\lambda>0$ and
$h\in C([-1,1]^d)$, the comparison principle holds for subsolutions of
$f-\lambda H_\dagger f=h$ and supersolutions of $f-\lambda H_\ddagger f=h$.
\end{proposition}
\begin{proof}
In order to apply \cite[Proposition 4.5]{KraaijMahe}, three conditions are required.
\\\\
\noindent
First of all, we need the existence of a \emph{good containment function} for the generating set of Hamiltonians $\{H_J\}_{J \in \mathcal{J}}$, see \cite[Definition 4.2]{KraaijMahe}, that is a twice continuously differentiable function $\Upsilon : E \rightarrow [0,\infty)$ such that:
\begin{itemize}
\item there exists a point $x_0 \in E$ with $\Upsilon(x_0)=0$;
\item for every $c \geq 0$, the set $\{x \in E\,|\,\Upsilon(x) \leq c\}$ is compact;
\item we have $\max_{J \in \mathcal{J}}\sup_{z \in E_J}H_J(z,\nabla \Upsilon(z)) < \infty$.
\end{itemize}
Notice that, since in our setting $E=[-1,1]^d$ is compact and $H_J(z,0)=0$ for all $J$ and $z$, the function $\Upsilon\equiv0$ is  always a good containment function.
To prove the proposition it therefore suffices to verify the other two conditions.
\\\\
\noindent
The second condition is the existence of a \emph{good penalization function}, see \cite[Definition 4.3]{KraaijMahe}. Following the same notation we take $\Psi(x,y):=\frac12|x-y|^2$, which vanishes if and only if $x=y$, is twice continuously differentiable, and satisfies $\nabla\Psi(\cdot,y)(x)=x-y=-\nabla\Psi(x,\cdot)(y)$.
\\\\
\noindent
In order to verify the third condition below, we will use the following two properties of the Hamiltonians, which play the role of \cite[Conditions 4.7 and 4.8]{KraaijMahe} in our multi-dimensional setting:
\begin{itemize}
    \item[(a)] $H_\emptyset$ is coercive uniformly on $E$, i.e.
    $$\lim_{|p|\to\infty}\inf_{x\in E}H_\emptyset(x,p)=\infty;$$
    \item[(b)] for $J=(J_-,J_+)\in\mathcal J$, $x\in E_J$ and $p\in\R^d$: if $p_i\le0$ for $i\in J_-$ and $p_i\ge0$ for $i\in J_+$, then $H_J(x,p)\le H_\emptyset(x,p)$, while if $p_i\ge0$ for $i\in J_-$ and $p_i\le0$ for $i\in J_+$, then $H_J(x,p)\ge H_\emptyset(x,p)$.
\end{itemize}
Observe that (b) follows by direct inspection of the definition of the $H_J$, since
$$
H_\emptyset(x,p)-H_J(x,p)=\sum_{i\in J_-}b_i(x)\big(e^{-p_i}-1\big)+\sum_{i\in J_+}b_i(x)\big(e^{p_i}-1\big).
$$
In order to verify (a), note that since $b_i>0$ on the compact set
$[-1,1]^d$, $b_0:=\min_i\min_{x\in[-1,1]^d}b_i(x)>0.$
Hence
$ \inf_{x\in[-1,1]^d}H_\emptyset(x,p)
\ge 2b_0\sum_{i=1}^d(\cosh p_i-1)\to\infty$
as $|p|\to\infty$.
\\\\
\noindent
We are now in a position to verify the last condition, namely \cite[Eq.~(4.4)]{KraaijMahe} in \cite[Proposition 4.5]{KraaijMahe}, which we now recall. Fix $\lambda>0$, $h\in C([-1,1]^d)$, a subsolution $u$ of $f-\lambda H_\dagger f=h$ and a supersolution $v$ of $f-\lambda H_\ddagger f=h$. Since $\Upsilon\equiv0$, \cite[Lemma 4.4]{KraaijMahe} provides, for all $\alpha,\varepsilon>0$, points $x_\alpha=x_{\alpha,\varepsilon}$, $y_\alpha=y_{\alpha,\varepsilon}\in E$ such that
$$
\frac{u(x_\alpha)}{1-\varepsilon}-\frac{v(y_\alpha)}{1+\varepsilon}-\alpha\Psi(x_\alpha,y_\alpha)
=\sup_{x,y\in E}\Big\{\frac{u(x)}{1-\varepsilon}-\frac{v(y)}{1+\varepsilon}-\alpha\Psi(x,y)\Big\}.
$$
Setting $p_\alpha:=\alpha\nabla\Psi(\cdot,y_\alpha)(x_\alpha)=\alpha(x_\alpha-y_\alpha)$, condition \cite[Eq.~(4.4)]{KraaijMahe} reads
$$
\liminf_{\varepsilon\to0}\ \liminf_{\alpha\to\infty}\Big(H_\dagger(x_{\alpha},p_{\alpha})-H_\ddagger(y_{\alpha},p_{\alpha})\Big)\le0 ,
$$
and by \cite[Proposition 4.5]{KraaijMahe} it implies $u\le v$. It therefore suffices to show that, for every fixed $\varepsilon>0$,
\begin{equation}\label{eq:comp-goal}
\liminf_{\alpha\to\infty}\Big(H_\dagger(x_\alpha,p_\alpha)-H_\ddagger(y_\alpha,p_\alpha)\Big)\le0 .
\end{equation}
Since $x_\alpha,y_\alpha\in[-1,1]^d$, we have $p_{\alpha,i}\le0$ if $x_{\alpha,i}=-1$, $p_{\alpha,i}\ge0$ if $x_{\alpha,i}=1$, $p_{\alpha,i}\ge0$ if $y_{\alpha,i}=-1$ and $p_{\alpha,i}\le0$ if $y_{\alpha,i}=1$. Hence, by (b), 
$$
H_J(x_\alpha,p_\alpha)\le H_\emptyset(x_\alpha,p_\alpha)
$$
for every $J$ with $x_\alpha\in E_J$, and $$H_J(y_\alpha,p_\alpha)\ge H_\emptyset(y_\alpha,p_\alpha)
$$
for every $J$ with $y_\alpha\in E_J$. As $J=\emptyset$ is always admissible, we obtain
$$
H_\dagger(x_\alpha,p_\alpha)=H_\emptyset(x_\alpha,p_\alpha),\qquad H_\ddagger(y_\alpha,p_\alpha)=H_\emptyset(y_\alpha,p_\alpha)\qquad\text{for all }\alpha>0.
$$
By \cite[Lemma 4.6]{KraaijMahe}, $\sup_\alpha H_\emptyset(y_\alpha,p_\alpha)=\sup_\alpha H_\ddagger(y_\alpha,p_\alpha)<\infty$, so that $(p_\alpha)_\alpha$ is bounded. Indeed, if this was not the case, then by (a) we would have $H_\emptyset(y_\alpha,p_\alpha)\ge\inf_{x\in E}H_\emptyset(x,p_\alpha)\to\infty$ along a subsequence, yielding a contradiction.
In particular, $|x_\alpha-y_\alpha|=|p_\alpha|/\alpha\to0$. Taking $\alpha_n\to\infty$ realizing the $\liminf$ in \eqref{eq:comp-goal}, by compactness we may assume $x_{\alpha_n},y_{\alpha_n}\to z$ and $p_{\alpha_n}\to p$, and the continuity of $H_\emptyset$ gives
$$
\lim_{n\to\infty}\Big(H_\dagger(x_{\alpha_n},p_{\alpha_n})-H_\ddagger(y_{\alpha_n},p_{\alpha_n})\Big)=H_\emptyset(z,p)-H_\emptyset(z,p)=0 .
$$
In summary, all the hypotheses of \cite[Proposition 4.5]{KraaijMahe} are satisfied, and therefore the comparison principle holds.

\end{proof}

\noindent
Since the comparison principle is one of the hypotheses of \cite[Theorem 5.8]{KraaijMahe}, we can
now apply this theorem to show that $(\bX_N)_N$ satisfies an LDP with speed $N$. The precise result is stated below.

\begin{theorem}\label{thm:pathLDP}
Let $x_N\in\bE^d_N$ with $x_N\to x_0\in[-1,1]^d$. Under $P_N^{x_N}$, the processes $(\bX_N)_N$
satisfy the LDP on $D_{[-1,1]^d}([0,T])$ with speed $N$ and good rate function
$$
I_{x_0}(\gamma)=\begin{cases}\displaystyle\int_0^TL(\gamma(s),\dot\gamma(s))\,ds,
&\gamma\in AC([0,T];[-1,1]^d),\ \gamma(0)=x_0,\\[4pt] +\infty,&\text{otherwise},\end{cases}
$$
where $L$ is the Legendre transform of $H_\dagger$.
\end{theorem}
\begin{proof}
The result is proved by verifying all conditions stated in \cite[Theorem 5.8 ]{KraaijMahe}. These concern the existence of an LDP for the initial data $(\bX_N(0))_N$, the existence of a good containment function, the comparison principle, and all the assumptions as stated in \cite[Assumption 5.5]{KraaijMahe}.

The first condition holds trivially: by assumption  the chain starts at the deterministic point $\bX_N(0)=x_N\in\bE^d_N$, where
$x_N\to x_0$, so the law of $\bX_N(0)$ is $\delta_{x_N}$, where $\delta_x$ denotes the Dirac measure at $x$ (not to be confused with the basis vectors $\delta_k\in\ell^2(\cE^d_N)$). It follows that $(\bX_N(0))_N$ satisfies the LDP with speed $r_N=N$ and good rate function
$$
I_0(x)=\begin{cases}0,&x=x_0,\\ +\infty,&x\neq x_0.\end{cases}
$$
The function $\Upsilon\equiv0$ is a good containment function, and the fact that the comparison principle holds has been proved in  Proposition~\ref{prop:comparison}.
It therefore suffices to verify \cite[Assumption 5.5]{KraaijMahe}. For the sake of readability, we recall the items of the latter assumption and we verify them one by one.
\begin{itemize}
\item First of all, we need to find a sequence of Polish subspaces $E_N \subseteq E$ satisfying $E = \lim_{N \rightarrow \infty} E_N$. We set $E_N \coloneqq \bE^d_N$, which is clearly Polish and $[-1,1]^d=\lim_N\bE^d_N$, in the sense that for every $x\in[-1,1]^d$ we can take $y_N:=\big(\lfloor Nx_i+\tfrac12\rfloor/N\big)_{i=1}^d\in\bE^d_N$, so that
$|y_N-x|\le\tfrac{\sqrt d}{2N}\to0$, verifying the definition of $E=\lim_NE_N$  \cite[Section 5.2]{KraaijMahe}.
\item Then we have to find a sequence $(A_N)_{N \geq 1} \subseteq C_b(E_N) \times C_b(E_N)$ for which both existence and uniqueness hold for the $D_{E_N}(\mathbb{R}^+)$ martingale problem for $(A_N,\mu)$, given any initial probability distribution $\mu$ over $E_N$. Identifying $\cE^d_N$ with $\bE^d_N$ via $k\mapsto k/N$, we view $A_N$ as an operator on
functions on $\bE^d_N$. Since $\bE^d_N$ is finite, every function on it is bounded and
continuous, so $A_N\subseteq C_b(\bE^d_N)\times C_b(\bE^d_N)$ and $A_N$ is a finite matrix,
hence a bounded linear operator. Its off-diagonal entries are nonnegative and its rows
sum to zero, so $(e^{tA_N})_{t\ge0}$ is a stochastic semigroup and $A_N$ is the generator
of a continuous-time Markov chain on $\bE^d_N$. The martingale problem for $(A_N,\mu)$ is well posed for every initial law $\mu$ on
$\bE^d_N$. Indeed, the Markov chain with transition semigroup $(e^{tA_N})_{t\ge0}$ and initial
law $\mu$ solves it (in particular, $\bX_N$ started from $\mu$ does), and the solution is
unique since $A_N$ is a bounded operator.

\item Denoting by $P^N_y$ the probability distribution which is the solution of the martingale problem for $(A_N,\delta_y)$, we require the mapping $y \mapsto P^N_y$ to be measurable with respect to the weak topology on the space of probability measures on the Skorokhod space of $E_N$-valued càdlàg paths. In our setting, the map
$y\mapsto P^N_y$ is in fact measurable, since $\bE^d_N$ is finite and it carries the discrete $\sigma$-algebra.

\item  The nonlinear generators (with speed $r_N=N\to\infty$) are introduced as follows: since $D(A_N)=C_b(\bE^d_N)$, we set
$$
\mathcal H_Nf:=\tfrac1Ne^{-Nf}A_Ne^{Nf},\qquad f\in C_b(\bE^d_N).
$$
This is well defined, i.e., for $x\in\bE^d_N$ it holds
$$
\mathcal H_Nf(x)=\sum_{i=1}^d\left[\frac{b_N^{i,+}(Nx)}N\Big(e^{N(f(x+\frac{e_i}N)-f(x))}-1\Big)
+\frac{b_N^{i,-}(Nx)}N\Big(e^{N(f(x-\frac{e_i}N)-f(x))}-1\Big)\right],
$$
where the terms involving points outside $[-1,1]^d$ are omitted, since
$b_N^{i,+}(Nx)=0$ if $x_i=1$ and $b_N^{i,-}(Nx)=0$ if $x_i=-1$. 

For the generating set $\{H_J\}_{J\in\mathcal J}$ shown above, it holds
$H_\dagger\subseteq\mathrm{ex\text{-}subLIM}_N\mathcal H_N$ and
$H_\ddagger\subseteq\mathrm{ex\text{-}superLIM}_N\mathcal H_N$ \cite[Definition 5.3]{KraaijMahe}. This corresponds to the last requirement of \cite[Assumption 5.5]{KraaijMahe}. To see the validity of this, fix $f\in C^2([-1,1]^d)$ and take
$$
f_N:=f|_{\bE^d_N},\qquad g_N:=\mathcal H_Nf_N.
$$
Since $f_N$ is the exact restriction of $f$, we have $f_N\wedge c=(f\wedge c)|_{\bE^d_N}$ and
$f_N\vee c=(f\vee c)|_{\bE^d_N}$, and $\sup_N\|f_N\|_\infty\le\|f\|_\infty$. Hence
$$
\mathrm{LIM}\,f_N\wedge c=f\wedge c, \qquad \mathrm{LIM}\,f_N\vee c=f\vee c,
$$
which are
\cite[Eq. (5.4) and (5.7)]{KraaijMahe}.

Moreover, by Taylor's theorem,
$$|N(f(x\pm\tfrac{e_i}N)-f(x))|\le\|\nabla f\|_\infty+\tfrac12\|D^2f\|_\infty=:M_f$$ for all $N\ge1$, $i\in\{1,\dots,d\}$ and
$x\in\bE^d_N$ with $x\pm\frac{e_i}N\in[-1,1]^d$. By Assumption~\ref{ass:standing}, there is $B>0$ such that $b_N^{i,\pm}(x)/N\le B$
for all $N$, $i$ and $x\in\cE^d_N$. Using $|e^a-1|\le e^{|a|}-1$, we find
$$
\sup_N\sup_{x\in\bE^d_N}|g_N(x)|\le2dB\big(e^{M_f}-1\big)=:C_f<\infty .
$$
This gives $\sup_N\sup_xg_N(x)<\infty$, $\inf_N\inf_xg_N(x)>-\infty$, and
$$\sup_N\frac1{v_N}\log\|g_N\|_\infty\le\sup_N\frac1{v_N}\log C_f<\infty$$ for any $v_N\uparrow\infty$,
which are  \cite[Eq. (5.5) and (5.8)]{KraaijMahe}.

Let $z_N\in\bE^d_N$ with $z_N\to z$. Every subsequence of $(z_N)_N$ has a further subsequence along which, for each $i\in\{1,\dots,d\}$, either $z_{N,i}=-1$ for all $N$, or $z_{N,i}=1$ for all $N$, or $z_{N,i}\in(-1,1)$ for all $N$. Along such a subsequence, let $J_-$ (resp.\ $J_+$) be the set of indices $i$ with $z_{N,i}=-1$ (resp.\ $z_{N,i}=1$), and $J:=(J_-,J_+)\in\mathcal J$; then $z\in E_J$. By Taylor's theorem,
$$N(f(z_N\pm\tfrac{e_i}N)-f(z_N))\to\pm \partial_if(z)$$
whenever $z_N\pm\frac{e_i}N\in[-1,1]^d$. 

By Assumption~\ref{ass:standing} and continuity of $b_i$, every rate that is allowed at $Nz_N$ satisfies 
$$
b_N^{i,\pm}(Nz_N)/N\to b_i(z).
$$
The only rates that are not allowed are the ones leaving the box, i.e. $b_N^{i,-}(Nz_N)=0$ for $i\in J_-$ (since $z_{N,i}=-1$) and $b_N^{i,+}(Nz_N)=0$ for $i\in J_+$ (since $z_{N,i}=1$).
Hence
$$
g_N(z_N)\to H_J(z,\nabla f(z))
$$
along such a subsequence. Since $z\in E_J$, we have 
$$H_\ddagger f(z)\le H_J(z,\nabla f(z))\le H_\dagger f(z).
$$
Thus every limit point of
$g_N(z_N)$ lies between $H_\ddagger f(z)$ and $H_\dagger f(z)$, so
$\limsup_Ng_N(z_N)\le H_\dagger f(z)\le(H_\dagger f)^*(z)$ and
$\liminf_Ng_N(z_N)\ge H_\ddagger f(z)\ge(H_\ddagger f)_*(z)$,\footnote{For a function $g$ on
$[-1,1]^d$, $g^*(z):=\inf_{\delta>0}\sup_{|y-z|<\delta}g(y)$ and
$g_*(z):=\sup_{\delta>0}\inf_{|y-z|<\delta}g(y)$ denote its upper and lower semicontinuous
envelope. In particular $g_*\le g\le g^*$.} which are precisely \cite[Eq. (5.6) and (5.9)]{KraaijMahe}.
\end{itemize}
As a result, Assumption 5.5 holds for $(\bX_N)_N$, with the generating set
$\{H_J\}_{J\in\mathcal J}$.\\

\par \noindent In summary, we have verified all the hypotheses of \cite[Theorem 5.8 (b)]{KraaijMahe} and  concluded that the processes $(\bX_N)_N$ satisfy an LDP
on $D_{[-1,1]^d}(\R^+)$ at speed $N$ with good rate function
\begin{align*}
I(\gamma) = \begin{cases} \displaystyle\int_0^\infty L(\gamma(s),\dot\gamma(s))\,ds, & \gamma(0)=x_0,\quad\gamma\in\AC(\R^+;[-1,1]^d),\\ +\infty, & \text{otherwise,}
\end{cases}
\end{align*}
where $L(x,v):=\sup_{p\in\R^d}\{\langle p,v\rangle-H_\dagger(x,p)\}$.\\
\par \noindent It remains to restrict to the finite interval $[0,T]$. The restriction map
$\pi_T:D_{[-1,1]^d}(\R^+)\to D_{[-1,1]^d}([0,T])$, $\pi_T(\gamma):=\gamma|_{[0,T]}$, is continuous in
the Skorokhod topology at every $\gamma$ that is continuous at $T$, in particular at
every $\gamma$ with $I(\gamma)<\infty$, since such $\gamma$ is absolutely continuous \cite[Lemma 4]{Lindvall}. Since
$I$ is a good rate function, the extended contraction principle (see e.g.\
\cite[Section 3]{PuhalskiiWhitt}) shows that $(\bX_N|_{[0,T]})_N$ satisfies the LDP on
$D_{[-1,1]^d}([0,T])$ with good rate function
$$
I_{x_0}(\gamma)=\inf\{I(\tilde\gamma):\ \tilde\gamma\in D_{[-1,1]^d}(\R^+),\ \pi_T(\tilde\gamma)=\gamma\}.
$$
We are going to identify this infimum. Since $E_\emptyset=[-1,1]^d$, $H_\emptyset$ always takes part in the
maximum defining $H_\dagger$, so $H_\dagger(x,p)\ge H_\emptyset(x,p)=\sum_{i=1}^d2b_i(x)(\cosh p_i-1)\ge0$, while
$H_\dagger(x,0)=0$ because $H_J(x,0)=0$ for all $J$. Consequently
$$
L(x,v)\ge\langle 0,v\rangle-H_\dagger(x,0)=0\qquad\text{and}\qquad
L(x,0)=-\inf_pH_\dagger(x,p)=0 .
$$
Now let $\gamma\in\AC([0,T];[-1,1]^d)$ with $\gamma(0)=x_0$. The extension
$\tilde\gamma(t):=\gamma(t\wedge T)$ is absolutely continuous with $\dot{\tilde\gamma}=0$ on
$(T,\infty)$, so $$
I(\tilde\gamma)=\int_0^TL(\gamma,\dot\gamma)\,ds+\int_T^\infty L(\gamma(T),0)\,ds
=\int_0^TL(\gamma,\dot\gamma)\,ds.
$$
Since $L\ge0$, no extension has a smaller cost, and thus
$I_{x_0}(\gamma)=\int_0^TL(\gamma(s),\dot\gamma(s))\,ds$. If $\gamma(0)\neq x_0$ or $\gamma$ is not
absolutely continuous, then every extension $\tilde\gamma$ has the same defect, so that
$I(\tilde\gamma)=+\infty$, and hence $I_{x_0}(\gamma)=+\infty$. This concludes the proof of the theorem.
\end{proof}

\subsection{Characterization of the Lagrangian}\label{sec:lagrangian}
We can give an explicit characterization of the Lagrangian obtained from Theorem~\ref{thm:pathLDP}.
To this end, for $j\in\{\emptyset,-,+\}$, $b>0$ and $v\in\R$, let
\begin{align*}
L_j(b,v):=\sup_{q\in\R}\{qv-h_j(b,q)\},\qquad &h_\emptyset(b,q):=2b(\cosh q-1),\\ h_-(b,q):=b(e^q-1),\qquad &h_+(b,q):=b(e^{-q}-1),
\end{align*}
be the Lagrangians associated with the one-dimensional building blocks of the Hamiltonians $H_J$, cf.\ \cite[Definition 2.10]{KraaijMahe}. These are given explicitly by
$$
L_\emptyset(b,v)=v\,\operatorname{arsinh}\frac{v}{2b}-\sqrt{v^2+4b^2}+2b,
$$
$$
L_-(b,v)=\begin{cases}v\log\frac{v}{b}-v+b,&v\ge0,\\ +\infty,&v<0,\end{cases}
\qquad
L_+(b,v)=\begin{cases}-v\log\frac{-v}{b}+v+b,&v\le0,\\ +\infty,&v>0.\end{cases}
$$
Indeed, since $b>0$, the map $q\mapsto qv-2b(\cosh q-1)$ is smooth and strictly concave,
and an explicit computation shows that its maximizer satisfies $v=2b\sinh q^*$, i.e.\ $q^*=\operatorname{arsinh}\frac{v}{2b}$,
with $\cosh q^*=\frac{\sqrt{v^2+4b^2}}{2b}$. Substituting gives $L_\emptyset$. In particular
$L_\emptyset(b,v)\ge0$, with equality iff $v=0$. To find the formula for $L_-$, we first take $v>0$. Then  the maximizer of
$qv-b(e^q-1)$ is $q^*=\log\frac v{b}$, which gives the result. If $v=0$ the supremum equals
$b$ trivially.  If $v<0$ direct inspection shows that the expression tends to $+\infty$ as $q\to-\infty$. The formula for $L_+$
follows by the substitution $q\mapsto-q$, $v\mapsto-v$.

\begin{lemma}\label{lem:L-hull}
The Lagrangian $L(x,v)=\sup_{p\in\R^d}\{\langle p,v\rangle-H_\dagger(x,p)\}$ satisfies
$$
L(x,v)=\sum_{i=1}^d\ell_i(x,v_i),\qquad x\in[-1,1]^d,\ v\in\R^d,
$$
where, writing $b=b_i(x)$, we have $\ell_i(x,\cdot)=L_\emptyset(b,\cdot)$ if $x_i\in(-1,1)$, while
\begin{align*}
&\ell_i(x,w)=\begin{cases}L_-(b,w),&w>b,\\ 0,&0\le w\le b,\\ L_\emptyset(b,w),&w<0,\end{cases}\quad\text{if }x_i=-1,\\
&\ell_i(x,w)=\begin{cases}L_\emptyset(b,w),&w>0,\\ 0,&-b\le w\le0,\\ L_+(b,w),&w<-b,\end{cases}\quad\text{if }x_i=1.
\end{align*}
In particular $L\ge0$ and $L(x,0)=0$ for all $x\in[-1,1]^d$.
\end{lemma}

\begin{proof}
Since $H_\dagger(x,p)=\sum_{i=1}^dh_i^\dagger(x,p_i)$, the supremum over $p\in\R^d$ splits into $d$ one-dimensional suprema, so that 
$$
L(x,v)=\sum_{i=1}^d\ell_i(x,v_i),\qquad \ell_i(x,w):=\sup_{q\in\R}\{qw-h_i^\dagger(x,q)\}.
$$
Fix $i$ and write $b=b_i(x)$.
For $x_i\in(-1,1)$ we have $h_i^\dagger(x,\cdot)=h_\emptyset(b,\cdot)$ and $\ell_i(x,\cdot)=L_\emptyset(b,\cdot)$.
For $x_i=-1$, since $h_\emptyset(b,q)=h_-(b,q)+b(e^{-q}-1)$, we have (with $q=p_i\in \R$)
$$
h_i^\dagger(x,q)=\max\{h_\emptyset(b,q),h_-(b,q)\}=
\begin{cases} b(e^q-1), & q\ge0,\\ 2b(\cosh q-1), & q<0,\end{cases}
$$
a convex function with derivative  that jumps from $0$ to $b$ at $q=0$. A simple computation shows that the supremum in
$\ell_i(x,w)=\sup_q\{qw-h_i^\dagger(x,q)\}$ is attained at some $q<0$ if $w<0$,  at $q=0$ if
$w\in[0,b]$, and at some $q>0$ if $w>b$. As a result, 
$\ell_i(x,\cdot)=L_\emptyset(b,\cdot)$ on
$(-\infty,0]$, $\ell_i(x,\cdot)=0$ on $[0,b]$ and $\ell_i(x,\cdot)=L_-(b,\cdot)$ on $[b,\infty)$.
The case $x_i=1$ is symmetric with $q\mapsto-q$, using $h_+$ instead of $h_-$.
Finally, each $\ell_i(x,\cdot)$ is nonnegative and vanishes at $0$, which gives $L\ge0$ and $L(x,0)=0$.
This concludes the proof of the lemma.
\end{proof}

\section{Feynman--Kac representation}\label{sec:FK}
In the continuum, it is well known that the  Feynman-Kac formalism enhances a sophisticated representation of the heat kernel of a Schr\"{o}dinger operator in terms of a path integral. A similar statement holds in the discrete case.
The precise result we need is a special case of  \cite[Theorem~4.1]{GuneysuKellerSchmidt2016}, with zero magnetic field, finite graph, and counting measure, and it is stated below.

\begin{lemma}\cite[Theorem~4.1]{GuneysuKellerSchmidt2016}\label{lem:FK}
Let $S$ be a finite set, $m:S\to(0,\infty)$, $b:S\times S\to[0,\infty)$ symmetric,
$\mathcal A f(x)=\frac1{m(x)}\sum_yb(x,y)(f(y)-f(x))$ the generator of the associated
continuous-time Markov chain $(X_t)$, and $W:S\to\R$. Then for every $\varphi:S\to\R$, $t\ge0$
and $x\in S$,
$$
\E^x\Big[e^{-\int_0^tW(X_s)\,ds}\,\varphi(X_t)\Big]=\big(e^{t(\mathcal A-W)}\varphi\big)(x).
$$
\hfill$\diamond$
\end{lemma}

\noindent
We adapt this lemma to our case, that is, to the Schr\"{o}dinger operator  $H_N=-A_N+V_N$, with $S=\cE^d_N$, $m\equiv1$ and $b=b_N$. Since $b_N(x,y)=0$ unless $|x-y|_1=1$, the operator $\mathcal A$ of Lemma~\ref{lem:FK} coincides with $A_N$ in \eqref{eq:generator}.
With these data, the birth--death chain $(X_N(t))_{t\geq 0}$ has the same law as the jump process constructed in
\cite[Section~3]{GuneysuKellerSchmidt2016}, as both jump from $x$ to $\tau_i^\pm x$ at rate $b_N^{i,\pm}(x)$, $i=1,\dots,d$.
Its paths are c\`{a}dl\`{a}g, so the law of $\bX_N=X_N/N$ is a Borel measure on $\cD$
\cite[Theorem~14.5]{Billingsley}, and the expectation in Lemma~\ref{lem:FK} is $\E^{x_N}$.
\begin{corollary}\label{cor:kernel}
Let $H_N=-A_N+V_N$, let $k,l\in\cE^d_N$ and set $x_N:=k/N$. Then
\begin{equation}\label{eq:FKkernel}
K_N(T;k,l)=\langle\delta_l,e^{-TH_N}\delta_k\rangle
=\E^{x_N}\Big[e^{-\int_0^TV_N(X_N(t))\,dt}\,\mathbf 1\{\bX_N(T)=l/N\}\Big]
=Z_N^{x_N}\,Q_N^{x_N}\big(\bX_N(T)=l/N\big),
\end{equation}
where $X_N=N\bX_N$, $Z_N^{x_N}:=\E^{x_N}\big[e^{-\int_0^TV_N(X_N(t))dt}\big]\in(0,\infty)$, and
$Q_N^{x_N}$ is the Feynman--Kac probability measure on $\cD$ defined by
$$
Q_N^{x_N}(A):=\frac{1}{Z_N^{x_N}}\,\E^{x_N}\Big[\mathbf 1_A(\bX_N)\,
e^{-\int_0^TV_N(X_N(t))\,dt}\Big],\qquad A\subset\cD\text{ Borel}.
$$
Moreover, $K_N(T;k,l)>0$.
\end{corollary}

\begin{proof}
By Lemma~\ref{lem:FK} with $\mathcal A=A_N$, $W=V_N$ and $\varphi=\delta_l$,
$$
\E^{x_N}\Big[e^{-\int_0^TV_N(X_N(t))dt}\,\mathbf 1\{X_N(T)=l\}\Big]=(e^{-TH_N}\delta_l)(k)
=\langle\delta_k,e^{-TH_N}\delta_l\rangle=\langle\delta_l,e^{-TH_N}\delta_k\rangle,
$$
where the last step uses that $H_N$ is symmetric. The third equality in \eqref{eq:FKkernel} is
the definition of $Q_N^{x_N}$. Since $V_N$ is bounded for fixed $N$, the weight
$e^{-\int_0^TV_N}$ lies in $[e^{-T\max V_N},e^{T\max|V_N|}]$, so $Z_N^{x_N}\in(0,\infty)$.
Finally, as already highlighted in Section \ref{sec:setting}, $K_N(T;k,l)>0$ which is a direct consequence of Assumption~\ref{ass:standing0}, i.e. of the strict positivity of the edge weights between nearest neighbours, together with the connectedness of the grid graph on $\cE^d_N$.
\end{proof}

\noindent
The LDP for the processes $\bX_N=(\bX_N(t))_{t\in[0,T]}$, $N\in\mathbb N$, obtained from Theorem \ref{thm:pathLDP} can be tilted to an LDP for the Feynman--Kac probability measures. To see this,
we first recall that on account of hypothesis (V) of Assumption~\ref{ass:standing} there is a continuous function
$
V:[-1,1]^d\longrightarrow\mathbb R
$
such that
\begin{align}\label{eq:potential-convergence}
\sup_{x\in \bE^d_N}
\left|
\frac{V_N(Nx)}N-V(x)
\right|
\longrightarrow0.
\end{align}
For every c\`{a}dl\`{a}g path $\gamma:[0,T]\to\bE^d_N$,  it holds
$$
\frac1N\int_0^T V_N(N\gamma(s))\,ds
\longrightarrow
\int_0^T V(\gamma(s))\,ds,
$$
uniformly over such paths. Indeed,
$$
\begin{aligned}
\sup_{\gamma}
\left|
\frac1N\int_0^T V_N(N\gamma(s))\,ds
-
\int_0^T V(\gamma(s))\,ds
\right|
&\leq
T
\sup_{x\in \bE^d_N}
\left|
\frac{V_N(Nx)}N-V(x)
\right|\longrightarrow0.
\end{aligned}
$$
Consequently,
\begin{align}\label{eq:fk-exponential}
\exp\left\{
-\int_0^T V_N(N\gamma(s))\,ds
\right\}
=
\exp\left\{
-N\int_0^T V(\gamma(s))\,ds+o(N)
\right\},
\end{align}
uniformly over lattice-valued paths.
\\\\
\noindent
Recall from Corollary~\ref{cor:kernel} that
$$
Q_N^{x_N}(A)=\frac{1}{Z_N^{x_N}}\,\E^{x_N}\Big[\mathbf 1_A(\bX_N)\,
\exp\Big(-\int_0^TV_N(X_N(t))\,dt\Big)\Big],\qquad A\subset\cD\text{ Borel}.
$$
Since $P_N^{x_N}$ is the law of $\bX_N$ on $\cD$ and $X_N=N\bX_N$, this means that
$Q_N^{x_N}$ is the Feynman--Kac tilt of $P_N^{x_N}$:
\begin{equation}\label{exp tilt}
Q_N^{x_N}(d\gamma)=\frac1{Z_N^{x_N}}\exp\Big\{-\int_0^TV_N(N\gamma(t))\,dt\Big\}\,P_N^{x_N}(d\gamma).
\end{equation}
If we define $\Phi(\gamma):=-\int_0^TV(\gamma(t))\,dt$ for $\gamma\in\cD$, then $|\Phi|\le T\|V\|_\infty$, and $\Phi$
is continuous on $\cD$ which follows from the Skorokhod topology and dominated convergence.

By Theorem~\ref{thm:pathLDP} (with $\bX_N(0)=x_N\to x_0$), the uniform approximation
\eqref{eq:fk-exponential} and Varadhan's lemma \cite[Theorem~4.3.1]{DZ}, applied to $\Phi$ and to $\Phi+f$
for $f\in C_b(\cD)$, we obtain
$$
\lim_{N\to\infty}\frac1N\log Z_N^{x_N}=-c_{x_0},
$$
where
$$
c_{x_0}:=\inf\Big\{\int_0^T\big[L(\gamma,\dot\gamma)+V(\gamma)\big]\,dt:\
\gamma\in\AC([0,T];[-1,1]^d),\ \gamma(0)=x_0\Big\},
$$
as well as
$$
\lim_{N\to\infty}\frac1N\log\int e^{Nf}dQ_N^{x_N}=\sup_\gamma\{f(\gamma)-I^{\mathrm{FK}}_{x_0}(\gamma)\}.
$$
Finally, since $I^{\mathrm{FK}}_{x_0}$ is a good rate function, the limits above and \cite[Theorem~4.4.13]{DZ} (equivalently, the tilted LDP \cite[Theorem~III.17]{denHollander}, since $\Phi$ is bounded and continuous and $I_{x_0}$ is good) show that $(Q_N^{x_N})_N$ satisfies the LDP on
$\cD$ with speed $N$ and good rate function
$$
I^{\mathrm{FK}}_{x_0}(\gamma)=\begin{cases}
\displaystyle\int_0^T\big[L(\gamma(t),\dot\gamma(t))+V(\gamma(t))\big]\,dt-c_{x_0},
&\gamma\in\AC([0,T];[-1,1]^d),\ \gamma(0)=x_0,\\[3mm]
+\infty,&\text{otherwise}.
\end{cases}
$$

\subsection{LDP for normalized heat kernel and Gibbs measure}
Recall from Corollary~\ref{cor:kernel} that, for $k,l\in\cE^d_N$ and $x_N=k/N$, $y_N=l/N$,
$$
K_N(T;k,l)=\langle\delta_l,e^{-TH_N}\delta_k\rangle=Z_N^{x_N}\,Q_N^{x_N}\big(\bX_N(T)=y_N\big).
$$
We start analysing the normalized kernel measures on $[-1,1]^{2d}$ defined in Section \ref{sec:setting}, namely
$$
\mu_N^T(\Gamma):=\frac1{Z_N}\sum_{\substack{k,l\in\cE^d_N\\ (k/N,\,l/N)\in\Gamma}}K_N(T;k,l),
\qquad Z_N:=\sum_{k,l\in\cE^d_N}K_N(T;k,l),\qquad \Gamma\subseteq[-1,1]^{2d}\text{ Borel}.
$$
By Corollary~\ref{cor:kernel},
$$
\mu_N^T(\Gamma)=\frac1{Z_N}\sum_{\substack{k,l\in\cE^d_N\\ (k/N,\,l/N)\in\Gamma}}
Z_N^{k/N}\,Q_N^{k/N}\big(\bX_N(T)=l/N\big).
$$
To prove that  $(\mu_N^T)_N$ admits an LDP we proceed according to the following strategy.

First, we show that $\mu_N^T$ is exactly the law of the endpoint pair
$(\bX_N(0),\bX_N(T))$ under a Feynman--Kac path measure
$Q_N^{\mathrm{unif}}$, namely, the law of the chain started from the
uniform distribution on $\bE^d_N$ and reweighted by
$\exp\{-\int_0^T V_N(X_N(t))\,dt\}$
(Lemma~\ref{lem:muG-identity}).

Second, since the uniform initial law satisfies an LDP with the
trivial rate function, the results of Section~\ref{sec:LDP} yield
a path LDP for the unweighted chain started from the uniform
distribution, with no constraint on the initial point
(Proposition~\ref{prop:unconstrained}). The ensuing rate function is further characterized in Lemma \ref{lem:cglob}.

Third, by applying the contraction principle to this path LDP under
the continuous endpoint map
$\gamma\mapsto(\gamma(0),\gamma(T))$  (Remark~\ref{rmk:contract}), we obtain an LDP for the
endpoint pair under $P_N^{\mathrm{unif}}$.

Fourth, by Assumption~\ref{ass:standing}(V), the Feynman--Kac weight can be written
as $e^{N\Phi(\bX_N)+o(N)}$, uniformly on the support of
$P_N^{\mathrm{unif}}$, where
$$
\Phi(\gamma)=-\int_0^T V(\gamma(t))\,dt
$$
is bounded and continuous on path space.  Subsequently, applying the contraction principle once more, now to the
tilted path LDP under $Q_N^{\mathrm{unif}}$, yields the LDP for
$\mu_N^T$, which is stated in Theorem~\ref{thm:tilted-pair}.
\noindent
\\\\
As a byproduct, we also show that  the Gibbs measure at inverse temperature $\beta>0$, which is defined by
$$
\rho_N^\beta(A):=\frac{1}{\mathrm{Tr}\,e^{-\beta H_N}}\sum_{k\in\cE^d_N:\,k/N\in A}K_N(\beta;k,k) ,
\qquad A\subseteq[-1,1]^d\ \ \text{ Borel}
$$
satisfies an LDP (Theorem~\ref{thm:Gibbs}) and characterize the pertinent rate function.
\\\\
\noindent
The following definition is needed.
\begin{definition}
Let $\nu_N:=\frac1{(2N+1)^d}\sum_{k\in\cE^d_N}\delta_{k/N}$ be the uniform measure on $\bE^d_N$, and let
$P_N^{\mathrm{unif}}:=\frac1{(2N+1)^d}\sum_{k\in\cE^d_N}P_N^{k/N}$ be the law of $\bX_N$ on $\cD$ when $\bX_N(0)\sim\nu_N$,
with expectation $\E_N^{\mathrm{unif}}$. Let
\begin{align*}
Z_N^{\mathrm{unif}}:=&\E_N^{\mathrm{unif}}\Big[e^{-\int_0^TV_N(X_N(t))\,dt}\Big],\\
Q_N^{\mathrm{unif}}(A):=\frac1{Z_N^{\mathrm{unif}}}\,&\E_N^{\mathrm{unif}}\Big[\mathbf 1_A(\bX_N)\,e^{-\int_0^TV_N(X_N(t))\,dt}\Big],
\quad A\subseteq\cD\text{ Borel}.
\end{align*}
\hfill$\diamond$
\end{definition}
\noindent
With this definition at hand, we now show that the measure $\mu_N^T$ is the law of $(\bX_N(0),\bX_N(T))$ under $Q_N^{\mathrm{unif}}$.
\begin{lemma}\label{lem:muG-identity}
We have $Z_N=(2N+1)^dZ_N^{\mathrm{unif}}$, and for every Borel set $\Gamma\subseteq[-1,1]^{2d}$,
$$
\mu_N^T(\Gamma)=Q_N^{\mathrm{unif}}\big((\bX_N(0),\bX_N(T))\in\Gamma\big).
$$
That is, $\mu_N^T$ is the law of $(\bX_N(0),\bX_N(T))$ under $Q_N^{\mathrm{unif}}$.
\end{lemma}

\begin{proof}
Conditioning on $\bX_N(0)=k/N$, which has probability $\frac1{(2N+1)^d}$ under $\nu_N$, and using that
given this event $\bX_N$ has law $P_N^{k/N}$, Corollary~\ref{cor:kernel} gives, for all $k,l\in\cE^d_N$,
\begin{align*}
&\E_N^{\mathrm{unif}}\Big[\mathbf 1\{\bX_N(0)=\tfrac kN,\ \bX_N(T)=\tfrac lN\}\,e^{-\int_0^TV_N(X_N(t))dt}\Big] =\\
&=\frac1{(2N+1)^d}\,\E^{k/N}\Big[\mathbf 1_{\{\bX_N(T)=\tfrac lN\}}\,e^{-\int_0^TV_N(X_N(t))dt}\Big] =\frac1{(2N+1)^d}K_N(T;k,l).
\end{align*}
Summing over all $k,l\in\cE^d_N$ gives $Z_N^{\mathrm{unif}}=\frac{Z_N}{(2N+1)^d}$. Finally, summing  over the pairs
with $(k/N,l/N)\in\Gamma$ yields
$$
\E_N^{\mathrm{unif}}\Big[\mathbf{1}_\Gamma\big(\bX_N(0),\bX_N(T)\big)\,e^{-\int_0^TV_N(X_N(t))dt}\Big]
=\frac{Z_N}{(2N+1)^d}\,\mu_N^T(\Gamma)=Z_N^{\mathrm{unif}}\,\mu_N^T(\Gamma),
$$
and dividing by $Z_N^{\mathrm{unif}}$ yields the claim.
\end{proof}

\noindent
It is not difficult to see that the sequence of measures $(\nu_N)_N$  satisfies an LDP with trivial rate function. For sake of completeness we provide a proof below.
\begin{lemma}\label{lem:I0trivial}
The sequence $(\nu_N)_N$ satisfies the LDP on $[-1,1]^d$ with speed $N$ and good rate function
$I_0^{\mathrm{unif}}\equiv0$.
\end{lemma}
\begin{proof}
$I_0^{\mathrm{unif}}\equiv0$ is clearly  a good rate function, since $[-1,1]^d$ is compact.
For the upper bound, let $F\subseteq[-1,1]^d$ be closed. If $F\neq\emptyset$, then
$\frac1N\log\nu_N(F)\le0=-\inf_FI_0^{\mathrm{unif}}$, since $\nu_N(F)\le1$. If $F=\emptyset$, both sides equal
$-\infty$. For the lower bound, let $U\subseteq[-1,1]^d$ be nonempty and  open (relative to $[-1,1]^d$). Then $U$
contains a cube $\prod_{i=1}^d[a_i,a_i+\ell]\subseteq[-1,1]^d$ of some side length $\ell>0$, which contains a point of $\bE^d_N$ whenever
$N>1/\ell$. Hence $\nu_N(U)\ge\frac1{(2N+1)^d}$ for such $N$, and we obtain
$$
\liminf_{N\to\infty}\frac1N\log\nu_N(U)\ge\lim_{N\to\infty}\frac1N\log\frac1{(2N+1)^d}=0=-\inf_UI_0^{\mathrm{unif}}.
$$
\end{proof}

\noindent
Using $P_N^{\mathrm{unif}}$ we are now in a position to show that the processes $(\bX_N)_N$ satisfy the LDP on $\cD=D_{[-1,1]^d}([0,T])$.
\begin{proposition}\label{prop:unconstrained}
Under $P_N^{\mathrm{unif}}$, the processes $(\bX_N)_N$ satisfy the LDP on $\cD$ with
speed $N$ and good rate function
$$
I^{\mathrm{unif}}(\gamma):=\begin{cases}\displaystyle\int_0^TL(\gamma(t),\dot\gamma(t))\,dt,&\gamma\in\AC([0,T];[-1,1]^d),\\
+\infty,&\text{otherwise},\end{cases}
$$
with no constraint on $\gamma(0)$.
\end{proposition}

\begin{proof}
We argue as in the proof of Theorem~\ref{thm:pathLDP}, replacing the point-mass initial law by
$\nu_N$. Assumption~5.5 of \cite{KraaijMahe}, the containment function $\Upsilon\equiv0$ and the
comparison principle do not depend on the initial law, and well-posedness of the martingale problem
was verified for every initial law. By Lemma~\ref{lem:I0trivial} the initial laws $\nu_N$
satisfy the LDP with speed $N$ and rate function $I_0\equiv0$. Hence \cite[Theorem 5.8]{KraaijMahe}
yields the LDP on $D_{[-1,1]^d}(\R^+)$ with rate function
$I_0(\gamma(0))+\int_0^\infty L(\gamma,\dot\gamma)\,dt=\int_0^\infty L(\gamma,\dot\gamma)\,dt$ for
$\gamma\in\AC(\R^+;[-1,1]^d)$, and $+\infty$ otherwise. The restriction to $[0,T]$ is carried out
exactly as in the proof of Theorem~\ref{thm:pathLDP}, using the fact that $L\ge0$ and $L(x,0)=0$, now
without any constraint on $\gamma(0)$. This gives $I^{\mathrm{unif}}$.
\end{proof}

\noindent
We may get an explicit characterization of the global minimum of the variational problem.
\begin{lemma}\label{lem:cglob}
For $\theta,\eta\in[-1,1]^d$, let
$$
J_T^{(V)}(\theta,\eta):=\inf\Big\{I^{\mathrm{unif}}(\gamma)+\int_0^TV(\gamma(t))\,dt:\ \gamma\in\AC([0,T];[-1,1]^d),\
\gamma(0)=\theta,\ \gamma(T)=\eta\Big\},
$$
and $c_{\mathrm{glob}}:=\inf_{\theta,\eta\in[-1,1]^d}J_T^{(V)}(\theta,\eta)$. Then
$$
c_{\mathrm{glob}}=\inf_{\gamma\in\AC([0,T];[-1,1]^d)}\Big\{I^{\mathrm{unif}}(\gamma)+\int_0^TV(\gamma(t))\,dt\Big\}
=T\min_{x\in[-1,1]^d}V(x).
$$
\end{lemma}

\begin{proof}
The first equality follows by decomposing the infimum over $\gamma$ according to the endpoint
values $(\gamma(0),\gamma(T))=(\theta,\eta)$. For the second, $L\ge0$ gives
$I^{\mathrm{unif}}(\gamma)+\int_0^TV(\gamma)\ge T\min V$ for every $\gamma$. Conversely, for the constant path $\gamma\equiv x^*$, with $x^*\in[-1,1]^d$ a
minimizer of $V$, we have $I^{\mathrm{unif}}(\gamma)=\int_0^TL(x^*,0)\,dt=0$, since $L(x,0)=0$ for all
$x\in[-1,1]^d$, \textit{cf.} Section \ref{sec:lagrangian} and  Lemma \ref{lem:L-hull}. Hence equality holds which concludes the proof of the lemma.
\end{proof}

\noindent
The following remark turns out to be useful in applying the contraction principle.
\begin{remark}\label{rmk:contract}
The endpoint map $\Xi:\cD\to[-1,1]^{2d}$, $\Xi(\gamma):=(\gamma(0),\gamma(T))$, is continuous. Indeed, if $\gamma_n\to\gamma$ in $\cD$, there are continuous strictly increasing
bijections $\lambda_n$ of $[0,T]$ with $\varepsilon_n:=\sup_t|\gamma_n(\lambda_n(t))-\gamma(t)|\to0$. Since
$\lambda_n(0)=0$ and $\lambda_n(T)=T$, evaluating at $t=0$ and $t=T$ gives
$|\gamma_n(0)-\gamma(0)|+|\gamma_n(T)-\gamma(T)|\le2\varepsilon_n\to0$.
\hfill$\diamond$
\end{remark}

\noindent
The statement we can deduce from the previous intermediate results is the following.
\begin{theorem}\label{thm:tilted-pair}
It holds
\begin{enumerate}
  \item[(i)] $\frac{1}{N}\log Z_N^{\mathrm{unif}} \to -c_{\mathrm{glob}}$.
  \item[(ii)] The measures $\mu_N^T$ satisfy the LDP on $[-1,1]^{2d}$ with speed $N$ and good rate function
$K=J_T^{(V)}-c_{\mathrm{glob}}$.
\end{enumerate}
\end{theorem}

\begin{proof}
To prove (i) we let $\Phi(\gamma):=-\int_0^TV(\gamma(t))\,dt$, which is bounded and continuous on $\cD$ (see
Section~\ref{sec:FK}). 
By \eqref{eq:potential-convergence}, with $\zeta_N:=T\varepsilon_N^{(V)}\to0$,
$$
e^{-N\zeta_N}\,\E_N^{\mathrm{unif}}\big[e^{N\Phi(\bX_N)}\big]\le Z_N^{\mathrm{unif}}
\le e^{N\zeta_N}\,\E_N^{\mathrm{unif}}\big[e^{N\Phi(\bX_N)}\big].
$$
By Proposition~\ref{prop:unconstrained} and Varadhan's lemma \cite[Theorem~4.3.1]{DZ}
\begin{align*}
\frac1N\log\E_N^{\mathrm{unif}}\big[e^{N\Phi(\bX_N)}\big]\longrightarrow\sup_{\gamma\in\cD}\{\Phi(\gamma)-I^{\mathrm{unif}}(\gamma)\}
=\\ =-\inf_{\gamma\in\AC([0,T];[-1,1]^d)}\Big\{I^{\mathrm{unif}}(\gamma)+\int_0^TV(\gamma(t))\,dt\Big\}=-c_{\mathrm{glob}},
\end{align*}
using that $I^{\mathrm{unif}}=+\infty$ outside $\AC([0,T];[-1,1]^d)$ and Lemma~\ref{lem:cglob}. Hence
$\frac1N\log Z_N^{\mathrm{unif}}\to-c_{\mathrm{glob}}$.
\\\\
For (ii), it suffices to show that under $Q_N^{\mathrm{unif}}$, the pair $(\bar X_N(0),\bar X_N(T))$ satisfies the LDP
        on $[-1,1]^{2d}$ with speed $N$ and good rate function
        $$
          K(\theta,\eta) := J_T^{(V)}(\theta,\eta) - c_{\mathrm{glob}}.
        $$
Indeed, by Lemma~\ref{lem:muG-identity}, $\mu_N^T=Q_N^{\mathrm{unif}}\circ\Xi^{-1}$ is the law of $(\bar X_N(0),\bar X_N(T))$ under $Q_N^{\mathrm{unif}}$, so the
LDP for $\mu_N^T$ is precisely this statement.

By the previous estimates we obtain
$Q_N^{\mathrm{unif}}(d\gamma)\propto e^{N\Phi(\gamma)+o(N)}P_N^{\mathrm{unif}}(d\gamma)$, where the $o(N)$
term is uniform in $\gamma$. Since $\Phi$ is bounded and continuous and $I^{\mathrm{unif}}$ is a good rate function, the tilted LDP \cite[Theorem~III.17]{denHollander}  shows that the law of $\bX_N$ under $Q_N^{\mathrm{unif}}$ satisfies the LDP on
$\cD$ with speed $N$ and good rate function
$$
I^{\mathrm{FK}}(\gamma):=I^{\mathrm{unif}}(\gamma)-\Phi(\gamma)-\inf_{\cD}(I^{\mathrm{unif}}-\Phi)
=I^{\mathrm{unif}}(\gamma)+\int_0^TV(\gamma(t))\,dt-c_{\mathrm{glob}},
$$
where we used that  $I^{\mathrm{unif}}=+\infty$ outside $\AC([0,T];[-1,1]^d)$ and Lemma~\ref{lem:cglob}  to
identify $\inf_{\cD}(I^{\mathrm{unif}}-\Phi)=c_{\mathrm{glob}}$. Since the endpoint map $\Xi(\gamma)=(\gamma(0),\gamma(T))$ is
continuous on $\cD$ (Remark~\ref{rmk:contract}), the contraction principle  \cite[Theorem~4.2.1]{DZ} shows that
$(\bX_N(0),\bX_N(T))$ satisfies the LDP with good rate function
$$
\inf\big\{I^{\mathrm{FK}}(\gamma):\ \gamma\in\AC([0,T];[-1,1]^d),\ \gamma(0)=\theta,\ \gamma(T)=\eta\big\}
=J_T^{(V)}(\theta,\eta)-c_{\mathrm{glob}}=K(\theta,\eta).
$$
\end{proof}

\noindent
The previous observations also allow us to obtain a large deviation principle for the Gibbs state $\rho_N^\beta$.
\begin{theorem}\label{thm:Gibbs}
Let $\beta>0$. Then $\frac1N\log\mathrm{Tr}\,e^{-\beta H_N}\to-\beta\min_{[-1,1]^d}V$, and $(\rho_N^\beta)_N$
satisfies an LDP on $[-1,1]^d$ with speed $N$ and good rate function
$$
I_\rho(\theta)=2\inf_{\eta\in[-1,1]^d}J^{(V)}_{\beta/2}(\theta,\eta)-\beta\min V=J^{(V)}_\beta(\theta,\theta)-\beta\min V .
$$
\end{theorem}
\begin{proof}
We apply the previous results with $T=\beta/2$. Thus in the following $\mu_N^T$, $Z_N$ and $K$ refer to
time $\beta/2$. Since $H_N$ is real symmetric, $e^{-\beta H_N}=e^{-\frac\beta2H_N}e^{-\frac\beta2H_N}$ gives
$$
K_N(\beta;k,k)=\sum_{j\in\cE^d_N}K_N(\beta/2;k,j)^2 .
$$
For $A\subseteq[-1,1]^d$ let 
$$
S_A:=\sum_{k\in\cE^d_N:\,k/N\in A}\ \sum_{j\in\cE^d_N}K_N(\beta/2;k,j)=Z_N\,\mu_N^T(A\times[-1,1]^d).
$$
 All terms
are positive and there are at most $(2N+1)^{2d}$ of them, so by the Cauchy--Schwarz inequality and the inequality
$\sum x_i^2\le(\sum x_i)^2$, we obtain
$$
\frac{S_A^2}{(2N+1)^{2d}}\le\sum_{k\in\cE^d_N:\,k/N\in A}K_N(\beta;k,k)\le S_A^2 .
$$
By Lemma~\ref{lem:muG-identity}, Theorem~\ref{thm:tilted-pair}(i) and Lemma~\ref{lem:cglob},
$\frac1N\log Z_N\to-\frac\beta2\min V$. In particular, by taking $A=[-1,1]^d$, we find $S_{[-1,1]^d}=Z_N$, and therefore
$\frac1N\log\mathrm{Tr}\,e^{-\beta H_N}\to-\beta\min V$. Dividing (notice that both sides are $-\infty$ exactly when $A$ contains no point of $\bar E^d_N$) yields
$$
\frac1N\log\rho_N^\beta(A)=2\cdot\frac1N\log\mu_N^T\big(A\times[-1,1]^d\big)+O\Big(\frac{d\log N}N\Big).
$$
 If $A$ is closed, respectively open, so is
$A\times[-1,1]^d$, so Theorem~\ref{thm:tilted-pair}(ii) yields the LDP for $\rho_N^\beta$ with rate
$2\inf_\eta K(\theta,\eta)=2\inf_\eta J^{(V)}_{\beta/2}(\theta,\eta)-\beta\min V$. The rate function is good, as the
contraction of a good rate function under the projection $(\theta,\eta)\mapsto\theta$ on a compact space.

It remains to show the second identity. Since $K_N(\beta/2;k,l)=K_N(\beta/2;l,k)$, $\mu_N^T$ is invariant
under $(\theta,\eta)\mapsto(\eta,\theta)$, so by uniqueness of the rate function \cite[Lemma~4.1.4]{DZ},
$J^{(V)}_{\beta/2}(\theta,\eta)=J^{(V)}_{\beta/2}(\eta,\theta)$. Splitting a path from $\theta$ to $\theta$ of
duration $\beta$ at its midpoint $\eta=\gamma(\beta/2)$, which is allowed since the Lagrangian does
not depend on time, we get
$$
J^{(V)}_\beta(\theta,\theta)=\inf_\eta\big[J^{(V)}_{\beta/2}(\theta,\eta)+J^{(V)}_{\beta/2}(\eta,\theta)\big]
=2\inf_\eta J^{(V)}_{\beta/2}(\theta,\eta),
$$
thereby concluding the proof of the theorem.
\end{proof}

\section{Discussion}
In this work we obtained full LDPs for the heat kernel measures and the associated Gibbs states on an increasing sequence of lattice boxes. 
The main ingredient needed was Theorem \ref{thm:pathLDP}, that is, the existence of an LDP for the processes $(\bar{X}_N)_N$.
Under additional hypotheses (e.g. confining assumption on the potential $V$) we expect similar results to hold true for other, more general, graphs including infinite ones
Finally, we would like to point out to the reader that this procedure is suited to treat quantum spin systems in the semi-classical limit as well, as currently under investigation by the authors.

\section{Acknowledgments}
The author Christiaan J.F. van de Ven is supported by a  Marie Sk\l odowska-Curie Actions (MSCA) Fellowship for postdoctoral research, under project number 101210672--MACROQC and acknowledges the support of the European Commission. 
The author Pietro Tullio Falzoni  acknowledges the support of the INFN Sezione di Genova and of Gruppo Nazionale di Fisica Matematica, part of INdAM. The authors both thank Nicol\`{o} Drago for the useful discussions and comments.

\end{document}